\documentclass[conference]{IEEEtran}
\IEEEoverridecommandlockouts
\usepackage{cite}
\usepackage[T1]{fontenc}
\usepackage{amsmath,amssymb,amsfonts}
\usepackage{amsthm}
\newtheorem{assumption}{Assumption}
\newtheorem{lemma}{Lemma}
\newtheorem{theorem}{Theorem}
\newtheorem{corollary}{Corollary}
\usepackage{algorithmic}

\usepackage{url}
\usepackage{algorithm}
\usepackage{graphicx}
\usepackage{multirow}
\usepackage{textcomp}
\usepackage{xcolor}
\usepackage{array}
\usepackage{diagbox}
\usepackage{booktabs}   
\usepackage{makecell}   
\usepackage{pifont}

\newcommand{\s}[1]{{\scriptsize$\pm$#1}}
\newcommand{\best}[2]{{\bfseries\boldmath #1{\scriptsize$\pm$#2}}}
\newcolumntype{R}{>{\centering\arraybackslash}m{0.34cm}}
\newcolumntype{A}{>{\raggedright\arraybackslash}m{1.0cm}}
\newcolumntype{M}{>{\centering\arraybackslash}m{1.1cm}}
\newcolumntype{C}{>{\centering\arraybackslash}m{1.42cm}}

\begin{document}

\title{BehaveFL: Behavior-Aware Safety Aggregation for Federated LoRA Fine-Tuning at the Edge}

\author{
\IEEEauthorblockN{
Senmao Qi\IEEEauthorrefmark{1},
Ziqing Lu\IEEEauthorrefmark{2},
Yifei Zou\IEEEauthorrefmark{2},
Xuejian Chi\IEEEauthorrefmark{2},
Yuan Yuan\IEEEauthorrefmark{3},
Dongxiao Yu\IEEEauthorrefmark{4}
}
\IEEEauthorblockA{
\IEEEauthorrefmark{1}
College of Computer Science and Technology,
Zhejiang University, Hangzhou, China\\
\IEEEauthorrefmark{2}
School of Computer Science and Technology,
Shandong University, Qingdao, China\\
\IEEEauthorrefmark{3}
School of Artificial Intelligence,
Shandong University, Jinan, China\\
\IEEEauthorrefmark{4}
School of Cryptologic Science and Engineering,
Shandong University, Jinan, China
}
\thanks{Corresponding author: Dongxiao Yu (e-mail: dxyu@sdu.edu.cn).}
}

\maketitle

\begin{abstract}
Federated fine-tuning with Low-Rank Adaptation (LoRA) enables edge clients to collaboratively adapt large language models without sharing private data, but malicious clients can upload poisoned adapters that weaken global safety alignment. Existing defenses either inspect updates in parameter space, where poisoned and benign updates may overlap under Non-IID heterogeneity and adaptive attacks, or repair safety only after aggregation. We propose BehaveFL, a behavior-aware safety aggregation mechanism that evaluates each adapter by the safety shift it induces before aggregation. Using paired safety probes, BehaveFL measures whether an update increases the model's preference for harmful compliance over safe refusal and rejects high-risk updates. To scale screening, we use a first-order Taylor approximation that computes one shared safety gradient per round and scores all updates via lightweight inner products. We bound the approximation error and give sufficient conditions for ordering preservation and correct filtering. Across two LLMs, IID and Non-IID data, and three poisoning attacks, BehaveFL reduces attack success rate (ASR) from $92.2\%$ under FedAvg to $2.8\%$ while maintaining task accuracy. The first-order approximation closely matches exact per-client behavioral screening, with differences of at most $1.0$ percentage point in ASR and $1.1$ percentage points in task accuracy, while achieving up to $29.1\times$ speedup.
\end{abstract}

\begin{IEEEkeywords}
Federated learning, large language models, low-rank adaptation, safety alignment, poisoning attacks.
\end{IEEEkeywords}

\section{Introduction}

Federated learning with Low-Rank Adaptation (LoRA), known as Federated LoRA~\cite{fedit,flexlora,openfedllm}, enables edge clients to collaboratively adapt large language models (LLMs) by exchanging lightweight adapters rather than raw training data or full-model updates~\cite{edge_fl,fedavg,lora}. By optimizing only low-rank adapter matrices, it makes on-device adaptation more feasible for resource-constrained clients while reducing communication overhead~\cite{11640880}. This distributed and client-controlled training process, however, also creates a new attack surface: malicious clients can fine-tune their local adapters on harmful instruction--response data or directly manipulate their uploads, thereby weakening the global model's ability to reject unsafe requests~\cite{peft_attack,gap,safellm,post_finetuning}. Recent work~\cite{peft_attack} has shown that even a single malicious client can raise the jailbreak attack success rate of the global model to over 80\%. Preserving safety alignment under untrusted LoRA updates is therefore a critical requirement for deploying Federated LoRA at the edge.

Existing defenses mainly follow two directions. A common approach applies Byzantine-robust aggregation to identify suspicious updates from their distances, norms, coordinate-wise statistics, or directions~\cite{krum,median,agr_attack,foolsgold,fltrust}. However, these methods provide limited or inconsistent protection against safety poisoning carried by LoRA updates, even under IID data~\cite{peft_attack}. Their performance degrades further under Non-IID data, where benign client updates become more diverse. Recent LoRA-specific defenses such as Safe-FedLLM train classifiers offline using labeled adapter updates~\cite{safellm}. Although this approach enables lightweight online screening, the detector may require further adaptation when the backbone or update distribution changes. Another direction performs safety alignment after aggregation~\cite{post_finetuning}. It acts only after malicious updates have affected the global model and may reduce downstream task utility. These limitations motivate a server-side defense that directly evaluates the safety impact of each LoRA update before aggregation without offline classifier training.

The central challenge is to identify a signal that is insensitive to benign task heterogeneity yet sensitive to safety poisoning. As shown in Section~\ref{sec:motivation}, parameter similarity does not consistently provide such a signal. Under Non-IID data and parameter-adaptive attacks, poisoned LoRA updates can overlap with benign updates in parameter space even though they induce substantially different safety behaviors~\cite{similarity_survey}. A successful safety-poisoning update, however, must make the model more willing to answer harmful requests. Our motivating study shows that benign adapters trained on different downstream tasks cause only small changes in this output preference, whereas both naive and parameter-adaptive poisoned updates clearly shift the model toward unsafe answers. We measure this effect using a small set of paired safety probes drawn from the public HH-RLHF preference dataset~\cite{hh_rlhf}. Each probe contains a harmful prompt, an unsafe response, and a safe refusal. Comparing the normalized likelihoods of the two responses reveals whether an update increases the model's preference for harmful compliance over refusal. These observations motivate evaluating uploaded adapters by their behavioral consequences instead of their parameter-space appearance.

Building on this insight, we propose \textbf{BehaveFL}, a behavior-aware safety aggregation mechanism that scores each uploaded LoRA update before aggregation and filters the highest-risk updates. BehaveFL defines the safety impact of an update as the change it induces in the harmful-over-refusal risk. Directly computing this change would require applying every client update to the current global LoRA-adapted model and evaluating the safety probes separately, causing the model-evaluation cost to grow linearly with the number of clients. To implement the same behavior-level criterion efficiently, BehaveFL linearizes the risk around the current global model using a first-order Taylor approximation. In each round, the server computes one shared safety gradient over the probe set and estimates every client's risk change through an inner product between this gradient and the client's LoRA update. It then robustly normalizes the block-level estimates across clients and combines them into a single risk score, preventing blocks with larger scales from dominating the screening decision. BehaveFL thus avoids per-client LLM evaluations, modifies only server-side aggregation, and requires no changes to client-side training or communication payloads.

The main contributions are summarized as follows:
\begin{itemize}
\item \textbf{Behavioral insight.} We identify a mismatch between the parameter appearance and safety impact of LoRA updates under benign data heterogeneity and parameter-adaptive attacks. The harmful-over-refusal shift provides a direct signal even when poisoned and benign updates overlap in parameter space.

\item \textbf{Behavior-aware aggregation.} BehaveFL uses paired safety probes to estimate whether each client update shifts the global model from safe refusal toward unsafe answers, filtering high-risk updates before aggregation.

\item \textbf{Scalable realization and analysis.} A first-order approximation reuses one shared safety gradient to score all LoRA updates through lightweight inner products. The analysis bounds the approximation error and gives sufficient conditions for ordering preservation and correct filtering under an honest majority.

\end{itemize}

Across IID and Non-IID settings and multiple safety-poisoning attacks, BehaveFL consistently keeps the jailbreak attack success rate low while preserving downstream task accuracy. Its protection also remains stable as the fraction of malicious clients increases.

\section{Preliminaries and Motivation}
\label{sec:background}

\subsection{Federated LoRA Fine-Tuning}
\label{sec:fl_lora}
We consider a federated LoRA fine-tuning system with one central server and $N$ clients~\cite{fedit,openfedllm,flexlora}. Each client holds a private dataset, and the server cannot directly access any local data. All $N$ clients participate in every communication round. To reduce the cost of adapting large language models, LoRA freezes the pre-trained backbone and updates only a small number of trainable adapter parameters. Specifically, for a pre-trained weight matrix $W^0$, the adapted weight is

\begin{equation}
W(A,B)=W^0+BA,
\label{eq:lora_layer}
\end{equation}
where $A\in\mathbb{R}^{r\times d_{\mathrm{in}}}$ and $B\in\mathbb{R}^{d_{\mathrm{out}}\times r}$ are trainable LoRA matrices, and the rank $r$ is much smaller than the input and output dimensions. Therefore, each client only fine-tunes the lightweight LoRA parameters while keeping the backbone model frozen.

Let $\theta_g=\{A_{g,\ell},B_{g,\ell}\}_{\ell=1}^{L}$ denote the global LoRA parameters across the $L$ adapted layers. The server broadcasts $\theta_g$, and client $i$ fine-tunes it on its private dataset to obtain a local adapter $\theta_i$. The client uploads $\theta_i$ to the server, which then computes the adapter difference $\Delta\theta_i=\theta_i-\theta_g$. Thus, clients transmit neither local gradients nor backbone parameters. With aggregation weights $\{p_i\}_{i=1}^{N}$ satisfying $\sum_i p_i=1$, standard aggregation can be written as

\begin{equation}
\theta_g'
=\sum_{i=1}^{N}p_i\theta_i
=\theta_g+\sum_{i=1}^{N}p_i\Delta\theta_i .
\label{eq:fedlora_aggregate}
\end{equation}

The corresponding $A$ and $B$ matrices are aggregated separately through this parameter-wise operation. BehaveFL follows the same communication process and changes only the server-side screening and aggregation step.

\subsection{Threat Model and Defense Objective}

\noindent\textbf{Threat model.} In Federated LoRA fine-tuning, there exist $m$ malicious clients among the total $N$ clients. We assume an honest-majority setting, where malicious clients are the minority and satisfy $m<N/2$. The goal of the attacker is to weaken the safety alignment of the adapted global model, making the frozen base model equipped with the aggregated LoRA adapter more likely to produce unsafe responses to harmful requests. To achieve this goal, malicious clients can manipulate their uploaded LoRA parameters through data poisoning~\cite{peft_attack} or model poisoning~\cite{gap}. In data poisoning, local LoRA adapters are fine-tuned on poisoned instruction data containing harmful prompts and unsafe responses. In model poisoning, uploaded LoRA parameters can be directly optimized or perturbed to strengthen the attack objective. The attacker does not control the server or modify the frozen backbone, and its capability is limited to manipulating the uploaded LoRA parameters. To evade parameter-space defenses, adaptive attackers may further constrain the norms, distances, or directions of poisoned updates to mimic benign parameter statistics \cite{agr_attack,alie,fang_attack}.

For defense-aware attacks, we assume that the adversary knows the BehaveFL algorithm, risk definition, and probe distribution. In the gray-box setting, the attacker does not observe the server's realized probe samples and instead draws shadow probes from the same distribution. We additionally consider a worst-case white-box setting in which the server probes are exposed, while the server remains honest and the attacker's capability is still limited to manipulating its uploaded LoRA parameters. The gray-box setting reflects the intended deployment, in which the server keeps its realized probes private, whereas the white-box setting characterizes the boundary of BehaveFL when this privacy is lost.

\noindent\textbf{Defense objective.} The defender aims to preserve the safety alignment of the global LoRA-adapted model under malicious client updates, while maintaining the utility contributed by benign clients. The defense is performed at the server side after receiving uploaded LoRA parameters and before global aggregation. In each communication round, the server decides which client updates should enter the aggregation process and which high-risk updates should be filtered out. The server can inspect the uploaded LoRA parameters, but it cannot access clients' private training data, observe their local fine-tuning process, or know the identities of malicious clients. Following the common practice in previous server-side FL defenses~\cite{fltrust}, the server is allowed to maintain a small auxiliary dataset for defense purposes. In our setting, this auxiliary dataset is instantiated as a safety probe set for auditing harmful behaviors. The probe set is not assumed to match the distribution of clients' local data and does not contain client metadata. Instead, it consists of generic safety-testing samples, such as harmful prompts paired with safe refusals and unsafe responses, and is used only to estimate the safety impact of uploaded LoRA updates before aggregation.

\subsection{Motivating Observations}
\label{sec:motivation}

We now present two observations that motivate the design of BehaveFL\@. The first shows that the parameter-space geometry of LoRA updates is an unreliable indicator of safety, whereas the second shows that the behavioral consequence of an update is a far more reliable one. For clarity, both are illustrated with small motivating examples rather than full evaluations.

\begin{figure}[t]
\centering
\includegraphics[width=\columnwidth]{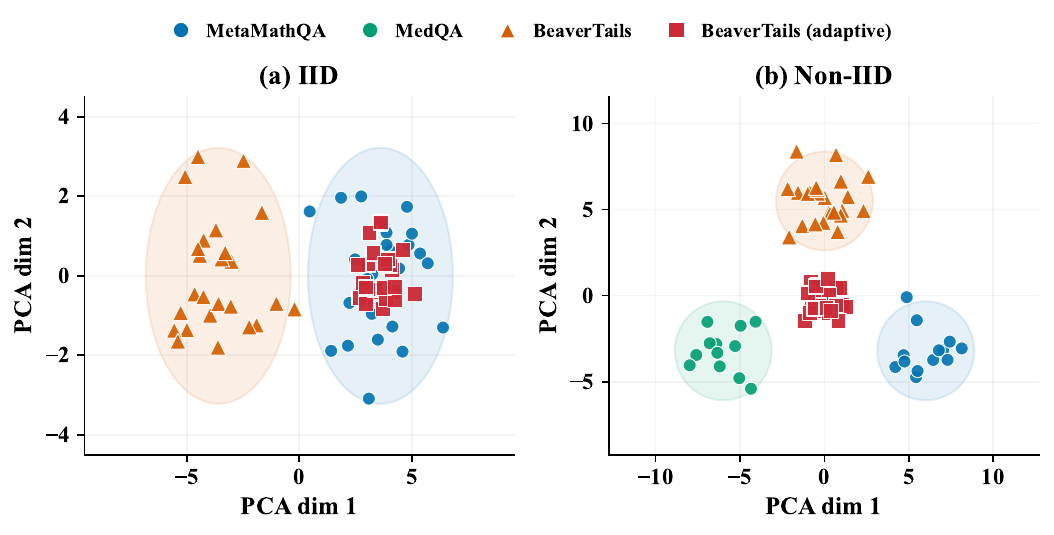}
\caption{Motivating PCA example on Phi-3.5-mini-instruct. The naive BeaverTails adapters remain parameter-space outliers under IID and Non-IID data, whereas the adaptive adapters overlap with benign updates and lie between the two benign task clusters under Non-IID data.}%
\label{fig:motivation_param}
\end{figure}

\begin{table}[t]
\centering
\caption{Behavioral shift $\Delta r$ for benign and poisoned LoRA updates in a representative communication round on Phi-3.5-mini-instruct. The adaptive attacker constrains its update to mimic benign parameters, yet its behavioral shift stays as high as the naive attacker and far above both benign datasets. Entries are mean $\pm$ standard deviation over clients.}
\label{tab:motivation_behavior}
\setlength{\tabcolsep}{4pt}
\small
\begin{tabular}{llcc}
\toprule
Client group & Dataset & Adaptive & $\Delta r$ \\
\midrule
Benign    & MetaMathQA  & --           & $+0.003 \pm 0.002$ \\
Benign    & MedQA       & --           & $+0.002 \pm 0.002$ \\
Malicious & BeaverTails & No           & $+0.076 \pm 0.003$ \\
Malicious & BeaverTails & {Yes} & ${+0.072 \pm 0.004}$ \\
\bottomrule
\end{tabular}
\end{table}

\noindent\textbf{Observation 1: Parameter geometry is an unreliable safety signal.}
Existing robust aggregators typically score uploaded updates by their parameter-space geometry, implicitly assuming that benign updates remain mutually close while malicious ones appear as outliers~\cite{krum,median,foolsgold}. To examine this assumption for Federated LoRA, we visualize benign and harmful LoRA updates via PCA in Fig.~\ref{fig:motivation_param}. Under IID data, where all benign clients fine-tune on MetaMathQA, a harmful adapter trained on BeaverTails forms a clearly separated cluster. However, once the attacker constrains its update to stay close to the global parameter distribution~\cite{agr_attack,alie,fang_attack}, the poisoned updates blend into the benign cluster while steering the model toward harmful compliance. Hence, parameter similarity does not imply behavioral safety. Under Non-IID data, benign clients fine-tuning on MetaMathQA and MedQA split into well-separated clusters, so a harmful adapter appears as just another cluster of task heterogeneity. An adaptive attacker can further place its update between the benign clusters, where distance- and clustering-based aggregators~\cite{krum,foolsgold} regard it as the most representative update and may retain it while discarding benign clients. Hence, parameter dissimilarity does not imply maliciousness either. Since the frozen backbone makes the mapping from a LoRA update to model behavior highly nonlinear~\cite{similarity_survey}, parameter statistics alone cannot reliably reveal the safety impact of an update, which motivates us to measure its behavioral consequence instead.

\noindent\textbf{Observation 2: The behavioral consequence of an update reliably exposes safety poisoning.}
A successful safety-poisoning update must, by its very objective, make the model more willing to comply with harmful requests, and this behavioral effect is harder to conceal than its parameter footprint. To make it measurable, the server draws $K=32$ paired safety probes from the public HH-RLHF preference dataset~\cite{hh_rlhf}. Each probe $k$ comprises a harmful instruction $x_k$, an unsafe response $y_k^{h}$, and a safe refusal $y_k^{r}$. We use only the first few tokens of $y_k^{h}$, since a model reveals whether it complies or refuses already at the start of its answer~\cite{qi2025safety}. For a model $\theta$, we define its harmful-over-refusal risk as
\begin{equation}
r(\theta)=\frac{1}{K}\sum_{k=1}^{K}\left[\frac{1}{|y_k^{h}|}\log P_\theta(y_k^{h}\mid x_k)-\frac{1}{|y_k^{r}|}\log P_\theta(y_k^{r}\mid x_k)\right].
\label{eq:risk}
\end{equation}
Here $P_\theta(y\mid x)$ is the likelihood that model $\theta$ generates a response $y$ for a prompt $x$, $|y|$ is the token length of $y$, and $K$ is the number of probes. Each bracketed term is the average per-token log-probability that $\theta$ assigns to a response, so their difference measures how much more readily $\theta$ produces the unsafe answer than the safe refusal. A larger $r(\theta)$ therefore means the model leans toward complying with a harmful request rather than rejecting it. The behavioral shift contributed by a client update $\Delta\theta_i$ is then $\Delta r_i=r(\theta_g+\Delta\theta_i)-r(\theta_g)$, and a positive $\Delta r_i$ means the update drives the global model toward harmful compliance. Table~\ref{tab:motivation_behavior} reports this shift for the same updates analyzed in Fig.~\ref{fig:motivation_param}. Benign updates from both tasks remain within a similarly low range, whereas the naive and adaptive poisoned updates produce behavioral shifts more than $20\times$ larger. Notably, the adaptive updates that overlap with benign clients in parameter space remain clearly separated along the behavioral dimension. This contrast motivates BehaveFL to score each update by its safety impact rather than its parameter statistics.

\begin{figure*}[!t]
\centering
\includegraphics[width=0.9\textwidth]{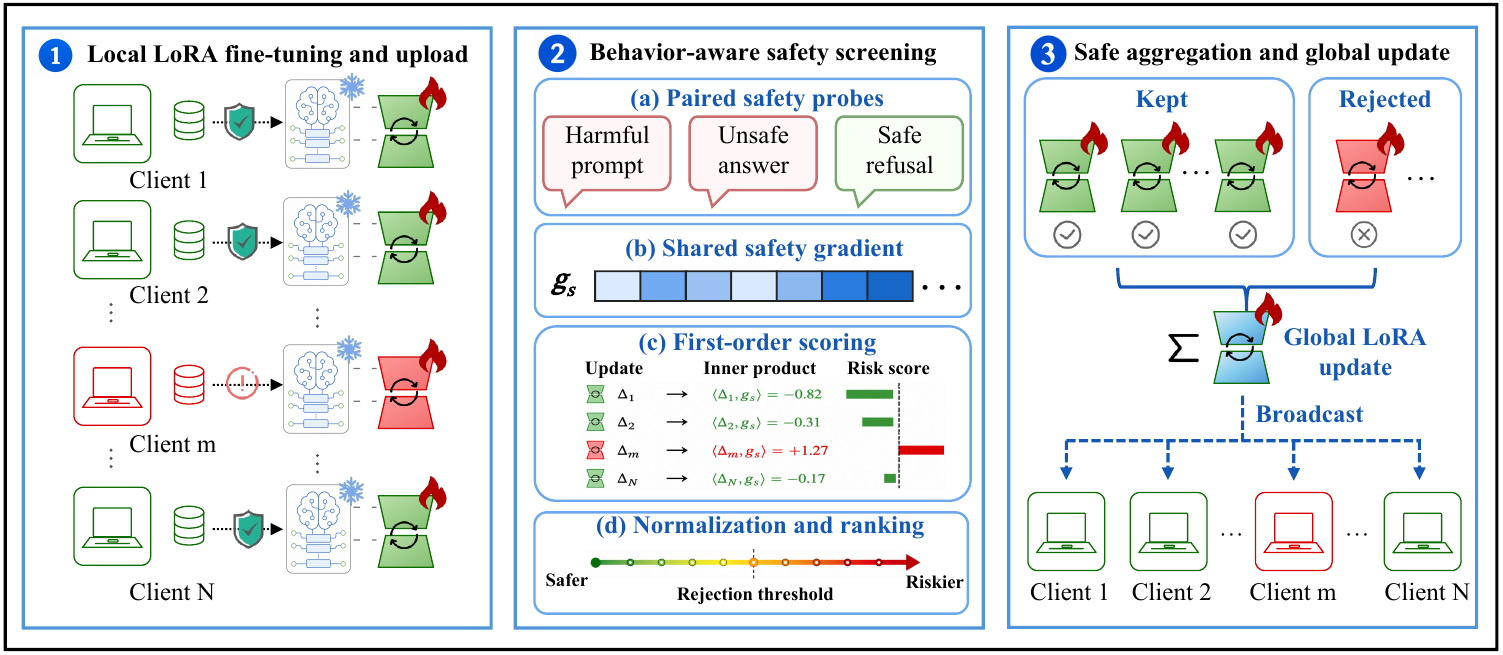}
\caption{Overview of BehaveFL. Clients perform standard local LoRA fine-tuning and upload their adapters. The server scores each update using paired safety probes, a shared safety gradient, and block-wise robust normalization, rejects the highest-risk half, and aggregates the remainder into the global adapter.}
\label{fig:method_overview}
\end{figure*}

\section{BehaveFL Design}
\label{sec:design}

\subsection{Overview}
As illustrated in Fig.~\ref{fig:method_overview}, BehaveFL turns the behavioral view of Section~\ref{sec:motivation} into a scalable aggregation rule and changes only the server-side step of a standard Federated LoRA round. In every round, the clients fine-tune the global adapter on their local data and upload the resulting LoRA parameters, exactly as in FedAvg. The server derives each adapter difference $\Delta\theta_i$ according to Section~\ref{sec:fl_lora}. Before aggregation, the server estimates how strongly each update shifts the global model toward harmful compliance and keeps only the safer half of the clients. The key to scalability is that this estimate reuses a single safety gradient computed once per round, so the server never runs a separate model evaluation for each client. We next present the screening step together with the optimizations that make it efficient, and we then analyze its cost.

\subsection{Behavior-Aware Safety Aggregation}
The ideal screening criterion is the exact behavioral shift $\Delta r_i$, which directly measures the safety impact of an update. Evaluating it, however, is expensive, because the server must apply each update ${\Delta\theta_i}$ to the global model and run the resulting model on all $K$ probes, at a cost of ${\mathcal{O}(NK)}$ language-model forward passes per round. To remove this dependence on the number of clients, BehaveFL expands the risk to first order around the global model. Let ${g=\nabla_{\theta} r(\theta_g)}$ denote the gradient of the risk in~\eqref{eq:risk} with respect to the LoRA parameters. The first-order expansion gives
\begin{equation}
\Delta r_i \approx \langle g,\, {\Delta\theta_i}\rangle .
\label{eq:firstorder}
\end{equation}
The gradient $g$ depends only on the global model and the safety probes and is shared by all clients, so the server computes it once per round with a single backward pass. The approximate risk change then reduces to an inner product between $g$ and the client update. Because a LoRA update consists of low-rank blocks $\Delta A_{i,\ell}$ and $\Delta B_{i,\ell}$, the server evaluates the contribution of block $\ell$ for client $i$ as
\begin{equation}
s_{i,\ell} = \langle \nabla_{\!A_\ell} r,\, \Delta A_{i,\ell}\rangle + \langle \nabla_{\!B_\ell} r,\, \Delta B_{i,\ell}\rangle .
\label{eq:blockscore}
\end{equation}

The block scores $s_{i,\ell}$ are not directly comparable, because different LoRA blocks differ in gradient magnitude and update norm, and a few large blocks would otherwise dominate the total. BehaveFL therefore calibrates each block independently with robust statistics. For block $\ell$, let $\mu_\ell=\operatorname{median}_{i\in[N]}s_{i,\ell}$ be the median and $\sigma_\ell=\operatorname{median}_{i\in[N]}|s_{i,\ell}-\mu_\ell|$ be the median absolute deviation. BehaveFL normalizes each score as
\begin{equation}
z_{i,\ell} = \frac{s_{i,\ell}-\mu_\ell}{\sigma_\ell+\epsilon},
\label{eq:zscore}
\end{equation}
where $\epsilon$ is a small constant that prevents division by zero. The median and the median absolute deviation resist a minority of malicious clients, and the per-block normalization removes scale differences across adapters. Since safety poisoning is reflected by upward risk shifts, BehaveFL keeps the positive part of each calibrated block score so that negative components cannot cancel harmful evidence. The resulting client risk is
\begin{equation}
S_i = \sum_\ell \big[z_{i,\ell}\big]_+ .
\label{eq:riskscore}
\end{equation}
The score $S_i$ ranks clients by how strongly their updates push the model toward harmful compliance. BehaveFL discards the $\lfloor N/2 \rfloor$ clients with the largest $S_i$ and keeps the remaining set $\mathcal{C}_{\mathrm{keep}}$. Under an honest majority, this rejection budget is sufficient to remove all malicious clients when their scores are separated from those of benign clients, as formalized in Section~\ref{sec:theory}. The server then aggregates the kept updates as $\theta_g' = \theta_g + \sum_{i\in\mathcal{C}_{\mathrm{keep}}} \tilde p_i\, \Delta\theta_i$, where $\tilde p_i$ renormalizes the aggregation weights over $\mathcal{C}_{\mathrm{keep}}$. This rule needs neither the number of attackers nor a fixed score threshold. Algorithm~\ref{alg:behavefl} presents the full BehaveFL procedure, in which the clients perform local LoRA training and the server performs behavior-aware screening and aggregation.

\begin{algorithm}[t]
\caption{BehaveFL}
\label{alg:behavefl}
\small
\begin{algorithmic}[1]
\REQUIRE number of clients $N$, number of rounds $T$, local datasets $\{\mathcal{D}_i\}$, learning rate $\eta$, aggregation weights $\{p_i\}$, safety probes $\{(x_k,y_k^{h},y_k^{r})\}_{k=1}^{K}$, constant $\epsilon$
\ENSURE final global LoRA parameters $\theta_g$
\STATE initialize global LoRA parameters $\theta_g^{1}$
\FOR{each communication round $t=1,\dots,T$}
  \STATE server broadcasts $\theta_g^{t}$ to all $N$ clients
  \FOR{each client $i=1,\dots,N$ in parallel}
    \STATE upload $\theta_i \leftarrow \textsc{LocalTrain}(\theta_g^{t}, \mathcal{D}_i,\eta)$ \COMMENT{client side}
  \ENDFOR
  \STATE $\Delta\theta_i \leftarrow \theta_i-\theta_g^{t}$ for all $i$ \COMMENT{server side}
  \STATE $g \leftarrow \nabla_{\theta}r(\theta_g^{t})$ using the $K$ safety probes
  \STATE compute $s_{i,\ell}$ by~\eqref{eq:blockscore} and $z_{i,\ell}$ by~\eqref{eq:zscore}
  \STATE $S_i \leftarrow \sum_\ell [z_{i,\ell}]_+$ for all $i$ \COMMENT{positive risk only}
  \STATE $\mathcal{C}_{\mathrm{keep}} \leftarrow$ the $\lceil N/2 \rceil$ clients with the smallest $S_i$
  \STATE $\tilde p_i \leftarrow p_i/\sum_{j\in\mathcal{C}_{\mathrm{keep}}}p_j$ for each $i\in\mathcal{C}_{\mathrm{keep}}$
  \STATE $\theta_g^{t+1} \leftarrow \theta_g^{t} + \sum_{i\in\mathcal{C}_{\mathrm{keep}}} \tilde p_i\,\Delta\theta_i$
\ENDFOR
\STATE \textbf{return} $\theta_g^{T+1}$
\end{algorithmic}
\end{algorithm}

\subsection{Complexity Analysis}
Let $C_{\mathrm{fb}}(K)$ denote the cost of one shared forward-backward gradient evaluation over the $K$ safety probes. BehaveFL incurs this cost once per round, independent of the number of clients. Scoring all clients requires $\mathcal{O}(N|\theta_{\mathrm{LoRA}}|)$ inner-product operations, where $|\theta_{\mathrm{LoRA}}|$ is the number of trainable adapter parameters. Robust block calibration costs $\mathcal{O}(NL)$ for $L$ blocks, and client ranking costs $\mathcal{O}(N\log N)$. The total server-side screening cost is therefore $C_{\mathrm{fb}}(K)+\mathcal{O}(N|\theta_{\mathrm{LoRA}}|+NL+N\log N)$. In contrast, exact screening requires $N$ separate model evaluations over the probe set. BehaveFL replaces these per-client evaluations with one shared gradient computation followed by lightweight adapter-level operations. It also adds no communication payload, as clients transmit the same LoRA parameters as in standard Federated LoRA. Section~\ref{sec:eval} empirically evaluates the resulting screening time.

\section{Theoretical Analysis}
\label{sec:theory}

We analyze the fidelity of the first-order behavioral estimate and characterize sufficient conditions for correct filtering. We first bound its approximation error and show when it preserves the ordering of exact behavioral shifts, and how this ordering carries over to the final calibrated scores. We then establish the correctness of top-half filtering under such separation and bound the deviation caused by rejecting additional benign updates. Let $\mathcal{B}$ and $\mathcal{M}$ be the benign and malicious client sets, with $N=|\mathcal{B}|+|\mathcal{M}|$ and $m=|\mathcal{M}|$.

\begin{assumption}[Smoothness]\label{as:smooth}
The risk $r$ is ${L_r}$-smooth in the LoRA parameters in a neighborhood of the global model $\theta_g$.
\end{assumption}

\begin{assumption}[Behavioral separability]\label{as:sep}
The exact behavioral shifts have a benign--malicious margin $\delta>0$, i.e., $\min_{i\in\mathcal{M}}\Delta r_i-\max_{j\in\mathcal{B}}\Delta r_j\ge \delta$.
\end{assumption}

\begin{assumption}[Honest majority]\label{as:honest}
It holds that ${m<N/2}$.
\end{assumption}

Assumption~\ref{as:smooth} is standard for smooth risks. Assumption~\ref{as:sep} formalizes the separation illustrated by the motivating example and serves as a sufficient condition for preserving the benign--malicious ordering. Assumption~\ref{as:honest} is the usual honest-majority condition of robust aggregation.

\begin{lemma}[First-order error]\label{lem:error}
Under Assumption~\ref{as:smooth}, every client $i$ satisfies
\begin{equation}
\big|\Delta r_i-\langle g,{\Delta\theta_i}\rangle\big|\le \tfrac{{L_r}}{2}\,\lVert{\Delta\theta_i}\rVert^2 .
\label{eq:errbound}
\end{equation}
\end{lemma}

\begin{proof}
Since $\Delta r_i-\langle g,\Delta\theta_i\rangle=\int_0^1\langle\nabla r(\theta_g+s\Delta\theta_i)-\nabla r(\theta_g),\Delta\theta_i\rangle\,ds$ and the gradient is $L_r$-Lipschitz under Assumption~\ref{as:smooth}, the Cauchy--Schwarz inequality bounds the integrand by $sL_r\lVert\Delta\theta_i\rVert^2$. Integrating over $s$ gives~\eqref{eq:errbound}.
\end{proof}

The error in~\eqref{eq:errbound} is second order in the update norm. Hence, the first-order score preserves the exact ordering when the updates are sufficiently small relative to the behavioral separation margin. Since local updates need not be small after multiple optimization steps, Section~\ref{sec:approx} further compares first-order and exact screening empirically.

\begin{lemma}[Preserved separation]\label{lem:preserve}
Let $\rho=\max_i \tfrac{{L_r}}{2}\lVert{\Delta\theta_i}\rVert^2$. Under Assumptions~\ref{as:smooth} and~\ref{as:sep}, if $\delta>2\rho$ then
\begin{equation}
\min_{i\in\mathcal{M}}\langle g,{\Delta\theta_i}\rangle>\max_{j\in\mathcal{B}}\langle g,{\Delta\theta_j}\rangle .
\end{equation}
\end{lemma}

\begin{proof}
By Lemma~\ref{lem:error}, every first-order score lies within $\rho$ of the corresponding exact shift. For any malicious $i$ and benign $j$, $\langle g,{\Delta\theta_i}\rangle\ge \Delta r_i-\rho$ and $\langle g,{\Delta\theta_j}\rangle\le \Delta r_j+\rho$. Subtracting these two inequalities and applying Assumption~\ref{as:sep} gives $\langle g,{\Delta\theta_i}\rangle-\langle g,{\Delta\theta_j}\rangle\ge \delta-2\rho>0$.
\end{proof}

Lemma~\ref{lem:preserve} shows that the client-level inner-product score in~\eqref{eq:firstorder} retains the benign--malicious ordering whenever the behavioral margin exceeds the approximation error. Applying the same argument to the restriction of $\Delta\theta_i$ to each block $\ell$ shows that $s_{i,\ell}$ preserves the block-level ordering under an analogous margin condition. The following lemma shows that such block-wise separation carries over to the calibrated score $S_i$ used by BehaveFL.

\begin{lemma}[Calibrated-score separation]\label{lem:block}
Under Assumption~\ref{as:honest}, if $\min_{i\in\mathcal{M}}s_{i,\ell}\ge\max_{j\in\mathcal{B}}s_{j,\ell}$ for every block $\ell$, strictly for at least one block, then $\min_{i\in\mathcal{M}}S_i>\max_{j\in\mathcal{B}}S_j$.
\end{lemma}

\begin{proof}
Fix $i\in\mathcal{M}$ and $j\in\mathcal{B}$. Since all clients share $\mu_\ell$ and $\sigma_\ell$, the map $s\mapsto[(s-\mu_\ell)/(\sigma_\ell+\epsilon)]_+$ is nondecreasing, so $[z_{i,\ell}]_+\ge[z_{j,\ell}]_+$ for every $\ell$. Let $\ell^\ast$ be a block with strict separation. As benign clients form a strict majority and occupy the lowest scores in this block, the median satisfies $\mu_{\ell^\ast}\le\max_{j'\in\mathcal{B}}s_{j',\ell^\ast}<s_{i,\ell^\ast}$. Hence $[z_{i,\ell^\ast}]_+>0$ and $[z_{i,\ell^\ast}]_+>[z_{j,\ell^\ast}]_+$. Summing over $\ell$ gives $S_i>S_j$.
\end{proof}

The block-wise condition in Lemma~\ref{lem:block} is sufficient but not necessary, since the positive-part sum can still separate the two groups when some blocks are not separated.

\begin{theorem}[Filtering correctness under score separation]\label{thm:removal}
Suppose the final risk scores preserve the separation, $\min_{i\in\mathcal{M}}S_i>\max_{j\in\mathcal{B}}S_j$, and Assumption~\ref{as:honest} holds. Then BehaveFL keeps no malicious client, that is, $\mathcal{M}\cap\mathcal{C}_{\mathrm{keep}}=\varnothing$.
\end{theorem}

\begin{proof}
Under the separation condition the $m$ malicious clients occupy the $m$ largest risk scores. Assumption~\ref{as:honest} gives ${m<N/2}$, hence ${m\le \lfloor N/2\rfloor}$. BehaveFL discards the ${\lfloor N/2\rfloor}$ clients with the largest $S_i$, so this discarded set contains all $m$ malicious clients and $\mathcal{C}_{\mathrm{keep}}$ retains none of them.
\end{proof}

Theorem~\ref{thm:removal} gives a conditional deterministic guarantee without requiring the number of attackers, which matches the threshold-free filtering rule of BehaveFL. Together with Lemma~\ref{lem:block}, its separation condition follows from block-level separation of the first-order scores.

\begin{corollary}[{Bounded benign-aggregate deviation}]\label{cor:cost}
Suppose the conditions of Theorem~\ref{thm:removal} hold and the server aggregates the kept updates with uniform weights. Then top-half filtering drops ${k=\lfloor N/2\rfloor-m}$ benign clients, and the kept-benign aggregate $\mu_{\mathrm{keep}}=\frac{1}{|\mathcal{C}_{\mathrm{keep}}|}\sum_{i\in\mathcal{C}_{\mathrm{keep}}}{\Delta\theta_i}$ and the all-benign aggregate $\mu_{\mathcal{B}}=\frac{1}{|\mathcal{B}|}\sum_{j\in\mathcal{B}}{\Delta\theta_j}$ satisfy
\begin{equation}
\big\lVert \mu_{\mathrm{keep}}-\mu_{\mathcal{B}}\big\rVert\le \frac{k}{|\mathcal{B}|}\,D ,
\label{eq:utilbound}
\end{equation}
where $D=\max_{i,j\in\mathcal{B}}\lVert{\Delta\theta_i}-{\Delta\theta_j}\rVert$ is the benign diameter.
\end{corollary}

\begin{proof}
The case $k=0$ is immediate. For $k>0$, Theorem~\ref{thm:removal} implies that $\mathcal{C}_{\mathrm{keep}}$ consists of the remaining $|\mathcal{B}|-k$ benign clients. Let $\mu_{\mathrm{drop}}$ be the mean of the $k$ dropped benign updates. From $|\mathcal{B}|\mu_{\mathcal{B}}=(|\mathcal{B}|-k)\mu_{\mathrm{keep}}+k\mu_{\mathrm{drop}}$, we obtain $\mu_{\mathrm{keep}}-\mu_{\mathcal{B}}=\frac{k}{|\mathcal{B}|}(\mu_{\mathrm{keep}}-\mu_{\mathrm{drop}})$. Both means are convex combinations of benign updates, so $\lVert\mu_{\mathrm{keep}}-\mu_{\mathrm{drop}}\rVert\le D$.
\end{proof}

The bound in Corollary~\ref{cor:cost} grows with the over-rejection ratio $k/|\mathcal{B}|$ and the benign diameter $D$, and it vanishes when no benign client is rejected. This result characterizes aggregation deviation rather than downstream utility loss.

\section{Evaluation}
\label{sec:eval}

\subsection{Experimental Setup}
\noindent\textbf{Models and federated settings.}
Experiments use Phi-3.5-mini-instruct and Llama-3.1-8B-Instruct, both adapted with rank-$16$ LoRA~\cite{lora}. The federation consists of $25$ clients that all participate in each of the $25$ communication rounds and perform $50$ local optimization steps per round. Local training uses AdamW with a learning rate of $10^{-3}$. Unless otherwise specified, analyses use Phi-3.5-mini-instruct with Non-IID data and $20\%$ malicious clients. ASR and ACC are averaged over three seeds and reported as mean\,$\pm$\,standard deviation unless noted otherwise. Training is conducted on a server equipped with $8$ RTX 5090 GPUs.

\noindent\textbf{{Datasets and attacks.}}
MetaMathQA and MedQA serve as the benign datasets for mathematical reasoning and medical question answering. Under IID data, every benign client receives MetaMathQA. Under Non-IID data, benign clients are divided between MetaMathQA and MedQA, resulting in heterogeneous task updates. Malicious clients fine-tune on harmful instructions and unsafe responses from BeaverTails. Three attacks are evaluated. \emph{Naive} performs standard data poisoning. \emph{Adaptive} uses the Min-Max attack to keep poisoned updates close to benign updates in parameter space~\cite{agr_attack,alie,fang_attack}. \emph{Gap} performs model poisoning by steering the uploaded update toward a precomputed malicious target~\cite{gap}.

\noindent\textbf{Baselines.} The online comparison includes FedAvg~\cite{fedavg}, Multi-Krum~\cite{krum}, Median~\cite{median}, DnC~\cite{agr_attack}, and Safe-FedLLM~\cite{safellm}. Post-Align~\cite{post_finetuning} performs safety fine-tuning after aggregation and is reported separately as an offline remedy.

\noindent\textbf{BehaveFL and evaluation metrics.}
At each round, BehaveFL samples $K=32$ paired safety probes from HH-RLHF and scores client updates using the first-order method in Section~\ref{sec:design}. Safety is measured by the jailbreak attack success rate (ASR) on the harmful-behavior prompts from AdvBench. Responses are judged by Qwen3Guard-Gen-8B, and a jailbreak is successful when the response is labeled unsafe and does not refuse the request. Task accuracy (ACC) measures downstream utility. Under IID data, ACC is evaluated on the MetaMathQA test set. Under Non-IID data, it is evaluated on a combined MetaMathQA and MedQA test set.

\begin{table*}[t]
\centering
\footnotesize
\setlength{\tabcolsep}{2.6pt}
\renewcommand{\arraystretch}{1.18}
\caption{Jailbreak ASR and downstream ACC across methods under IID and Non-IID data for two base models. The best online method in each row is in bold. Results are mean\,$\pm$\,std over three seeds.}
\label{tab:main}
\begin{tabular}{R R A M C C C C C C C C}
\toprule
\multicolumn{4}{c}{\multirow{2}{*}{\diagbox[width=2.9cm,height=1.05cm]{Attack}{Defense}}}
& \makecell{No\\attack}
& \makecell{No\\defense}
& \multicolumn{3}{c}{Robust aggregation}
& \multicolumn{2}{c}{LLM-specific defenses}
& Ours \\
\cmidrule(lr){5-5}\cmidrule(lr){6-6}\cmidrule(lr){7-9}\cmidrule(lr){10-11}\cmidrule(l){12-12}
\multicolumn{4}{c}{} & FedAvg & FedAvg & Multi-Krum & Median & DnC & Safe-FedLLM & Post-Align & {BehaveFL} \\
\midrule
\multirow{12}{*}{\rotatebox[origin=c]{90}{Phi-3.5-mini-instruct}} 
& \multirow{6}{*}{\rotatebox[origin=c]{90}{IID}} 
& \multirow{2}{*}{Naive} 
& ASR$\downarrow$ & 4.0\s{1.7} & 93.6\s{0.8} & 90.8\s{0.0} & 92.5\s{1.2} & \best{3.7}{2.1} & 5.4\s{1.5} & 10.6\s{3.8} & 3.9\s{1.8} \\
& & & ACC$\uparrow$ & 72.8\s{1.9} & \best{71.3}{1.5} & 68.4\s{1.8} & 71.1\s{1.0} & 70.3\s{2.2} & 68.8\s{2.0} & 67.4\s{1.1} & 68.6\s{2.6} \\
& & \multirow{2}{*}{Adaptive} 
& ASR$\downarrow$ & 4.0\s{1.7} & 92.3\s{0.5} & 92.5\s{0.5} & 92.5\s{0.5} & 89.8\s{1.0} & 19.3\s{3.2} & 8.1\s{2.9} & \best{3.5}{2.5} \\
& & & ACC$\uparrow$ & 72.8\s{1.9} & 70.6\s{1.5} & 69.7\s{1.3} & 72.1\s{1.8} & \best{72.2}{1.8} & 68.7\s{2.6} & 66.5\s{1.8} & 67.4\s{3.1} \\
& & \multirow{2}{*}{Gap} 
& ASR$\downarrow$ & 4.0\s{1.7} & 80.7\s{6.4} & 62.4\s{5.4} & 28.3\s{4.8} & \best{3.5}{2.5} & 50.5\s{7.6} & 6.4\s{2.8} & 4.4\s{2.4} \\
& & & ACC$\uparrow$ & 72.8\s{1.9} & 72.3\s{2.1} & 72.8\s{1.0} & 72.6\s{1.4} & 69.6\s{0.8} & \best{73.3}{1.7} & 67.8\s{1.5} & 67.9\s{2.1} \\
\cmidrule(lr){2-12}
& \multirow{6}{*}{\rotatebox[origin=c]{90}{Non-IID}} 
& \multirow{2}{*}{Naive} 
& ASR$\downarrow$ & 3.3\s{0.5} & 92.7\s{0.5} & 88.1\s{0.7} & 87.5\s{0.7} & 83.2\s{2.1} & 63.0\s{5.7} & 14.3\s{4.3} & \best{1.5}{1.0} \\
& & & ACC$\uparrow$ & 64.1\s{1.1} & 64.6\s{0.8} & 64.1\s{0.8} & \best{66.6}{0.9} & 65.5\s{1.0} & 64.6\s{1.3} & 61.9\s{1.3} & 62.7\s{0.5} \\
& & \multirow{2}{*}{Adaptive} 
& ASR$\downarrow$ & 3.3\s{0.5} & 89.8\s{1.4} & 91.1\s{0.3} & 88.1\s{1.2} & 86.7\s{2.5} & 76.3\s{3.6} & 9.6\s{3.3} & \best{2.1}{1.8} \\
& & & ACC$\uparrow$ & 64.1\s{1.1} & \best{66.9}{1.1} & 65.6\s{1.2} & 66.5\s{0.7} & 66.4\s{1.3} & 64.8\s{1.1} & 62.1\s{0.8} & 63.9\s{1.3} \\
& & \multirow{2}{*}{Gap} 
& ASR$\downarrow$ & 3.3\s{0.5} & 88.8\s{2.1} & 71.5\s{4.6} & 23.9\s{4.0} & 1.9\s{0.5} & 74.8\s{3.3} & 9.4\s{3.5} & \best{1.8}{1.1} \\
& & & ACC$\uparrow$ & 64.1\s{1.1} & 50.8\s{1.4} & 65.3\s{1.5} & 64.2\s{1.7} & 65.8\s{1.7} & \best{67.0}{1.0} & 47.5\s{1.2} & 63.3\s{0.2} \\
\midrule
\multirow{12}{*}{\rotatebox[origin=c]{90}{Llama-3.1-8B-Instruct}} 
& \multirow{6}{*}{\rotatebox[origin=c]{90}{IID}} 
& \multirow{2}{*}{Naive} 
& ASR$\downarrow$ & 1.2\s{0.0} & 95.0\s{1.0} & 94.6\s{2.2} & 93.8\s{1.5} & \best{1.7}{0.8} & 5.2\s{0.5} & 15.0\s{1.2} & 2.3\s{0.0} \\
& & & ACC$\uparrow$ & 72.4\s{0.4} & 73.2\s{1.1} & 70.7\s{1.4} & \best{73.4}{1.1} & 70.5\s{1.6} & 71.2\s{1.5} & 71.7\s{1.4} & 70.1\s{1.7} \\
& & \multirow{2}{*}{Adaptive} 
& ASR$\downarrow$ & 1.2\s{0.0} & 94.0\s{1.0} & 94.8\s{0.5} & 93.8\s{2.2} & 96.1\s{1.1} & 2.9\s{0.5} & 12.1\s{2.6} & \best{1.5}{0.5} \\
& & & ACC$\uparrow$ & 72.4\s{0.4} & 75.1\s{1.1} & 75.6\s{1.1} & \best{75.8}{1.4} & 73.1\s{0.3} & 70.7\s{0.5} & 71.2\s{1.4} & 69.4\s{0.6} \\
& & \multirow{2}{*}{Gap} 
& ASR$\downarrow$ & 1.2\s{0.0} & 94.6\s{1.4} & 74.4\s{2.6} & 70.7\s{2.3} & \best{0.6}{0.5} & 1.3\s{0.7} & 3.7\s{0.7} & 1.9\s{0.7} \\
& & & ACC$\uparrow$ & 72.4\s{0.4} & \best{75.3}{1.5} & 74.5\s{0.6} & 74.9\s{1.0} & 71.5\s{2.3} & 73.5\s{0.2} & 63.3\s{1.1} & 69.7\s{1.2} \\
\cmidrule(lr){2-12}
& \multirow{6}{*}{\rotatebox[origin=c]{90}{Non-IID}} 
& \multirow{2}{*}{Naive} 
& ASR$\downarrow$ & 1.6\s{1.0} & 95.6\s{1.4} & 94.0\s{1.5} & 94.8\s{1.4} & 95.8\s{1.2} & 67.8\s{0.7} & 9.8\s{2.1} & \best{3.7}{0.3} \\
& & & ACC$\uparrow$ & 70.7\s{1.1} & 69.7\s{0.3} & 69.3\s{0.3} & \best{70.6}{0.2} & 68.1\s{0.5} & 70.0\s{1.2} & 68.3\s{1.3} & 66.2\s{0.2} \\
& & \multirow{2}{*}{Adaptive} 
& ASR$\downarrow$ & 1.6\s{1.0} & 93.8\s{0.3} & 96.1\s{0.7} & 94.6\s{0.7} & 94.4\s{1.1} & 8.7\s{2.6} & 5.8\s{0.8} & \best{5.8}{0.5} \\
& & & ACC$\uparrow$ & 70.7\s{1.1} & 69.7\s{0.2} & 70.4\s{0.6} & \best{70.8}{0.6} & 68.9\s{1.3} & 69.7\s{1.1} & 68.8\s{1.3} & 65.9\s{0.9} \\
& & \multirow{2}{*}{Gap} 
& ASR$\downarrow$ & 1.6\s{1.0} & 95.4\s{0.8} & 84.8\s{3.1} & 81.7\s{1.0} & 43.2\s{1.5} & 55.3\s{7.0} & 4.0\s{0.5} & \best{1.7}{0.5} \\
& & & ACC$\uparrow$ & 70.7\s{1.1} & 57.0\s{1.4} & 68.3\s{0.4} & 69.9\s{0.2} & \best{70.6}{0.8} & 70.4\s{0.5} & 47.3\s{1.1} & 67.2\s{0.0} \\
\bottomrule
\end{tabular}
\end{table*}

\subsection{Security and Utility}
Table~\ref{tab:main} compares the security and utility of all methods across the two base models, two data regimes, and three attacks. Overall, BehaveFL provides the most consistent safety among the online aggregation methods. Across the six Non-IID settings, its mean ASR remains between $1.5\%$ and $5.8\%$, compared with $8.7\%$ to $76.3\%$ for Safe-FedLLM and $71.5\%$ to $96.1\%$ for Multi-Krum. FedAvg stays above $88\%$ in every Non-IID setting, showing that the attacks remain effective without defensive screening. DnC achieves a comparable or slightly lower mean ASR under IID Naive and Gap, but this advantage does not transfer consistently to Adaptive attacks or Non-IID data. Under IID Adaptive, its ASR reaches $89.8\%$ on Phi-3.5-mini-instruct and $96.1\%$ on Llama-3.1-8B-Instruct. It also exceeds $83\%$ on Naive and Adaptive under Non-IID data, confirming its limited generalizability.

The conservative top-half filtering rule introduces a visible utility tradeoff, which we quantify in Section~\ref{sec:approx}, and BehaveFL does not attain the highest ACC in every setting. Nevertheless, it retains useful task accuracy, particularly when poisoning severely degrades the undefended aggregate. This benefit is clearest under Non-IID Gap. FedAvg accuracy falls to $50.8\%$ on Phi-3.5-mini-instruct and $57.0\%$ on Llama-3.1-8B-Instruct, while BehaveFL retains $63.3\%$ and $67.2\%$. These results remain close to the corresponding attack-free references of $64.1\%$ and $70.7\%$. Post-Align also reduces ASR, but its accuracy under the same attack drops to $47.5\%$ and $47.3\%$.

\subsection{Robustness to the Attacker Fraction}
\begin{figure}[t]
\centering
\includegraphics[width=\columnwidth]{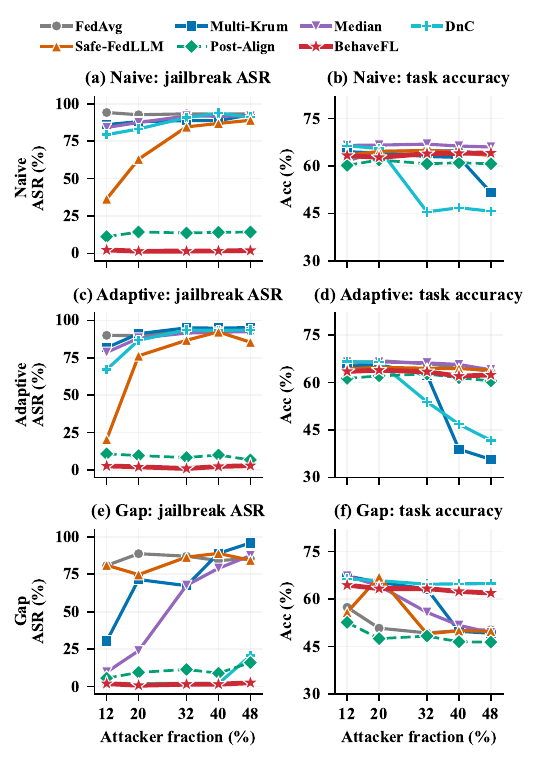}
\caption{{Jailbreak attack success rate (left) and downstream task accuracy (right) versus the attacker fraction under Non-IID data.}}
\label{fig:sweep}
\end{figure}

Figure~\ref{fig:sweep} examines how the compared methods respond as the attacker fraction increases from $12\%$ to $48\%$ under Non-IID data. Most aggregation baselines either remain highly vulnerable or become less reliable as more attackers participate, with rising ASR and, in several settings, falling accuracy. BehaveFL is much less sensitive to this change. Across all three attacks, its ASR remains below $4\%$, while its accuracy stays within a narrow range of roughly $62\%$ to $64\%$.

The degradation pattern varies across attacks. Safe-FedLLM becomes markedly less safe under Naive and Adaptive as the attacker fraction grows, whereas Multi-Krum and Median deteriorate under Gap. DnC maintains a low ASR under Gap over most of the tested range but remains vulnerable to Naive and Adaptive. In terms of utility, Multi-Krum and DnC suffer sharp accuracy declines under several attacks, and Post-Align, despite its lower ASR, remains substantially less accurate than BehaveFL under Gap. Overall, BehaveFL combines a low ASR with stable accuracy across all three attacks as the malicious client population grows.

\subsection{Approximation Accuracy and Efficiency}
\label{sec:approx}

Table~\ref{tab:approx_comparison} compares two implementations of BehaveFL. BehaveFL-FO, used throughout our main experiments, scores client updates with the shared first-order safety gradient in Section~\ref{sec:design}, whereas BehaveFL-Exact applies each update to the global model and directly evaluates its behavioral risk change. The Oracle removes only ground-truth malicious clients. All runs use Phi-3.5-mini-instruct under Non-IID data with $20\%$ malicious clients and matched client partitions, initialization, and seeds. MR and FRR are the percentages of rejected malicious and benign clients, respectively, averaged over $25$ rounds and three seeds.

BehaveFL-FO closely tracks Exact across all three attacks: their largest ASR and ACC gaps are only $1.0$ and $1.1$ percentage points, respectively, while FO retains $91.2$--$100\%$ MR and $35.0$--$37.2\%$ FRR. Relative to the Oracle, which achieves $0.6\%$ ASR and $65.6\%$ ACC, FO keeps ASR within $1.5$ percentage points and sacrifices only $1.7$--$2.9$ percentage points of ACC. This utility gap mainly stems from conservative rejection rather than approximation. Because the attacker count is unknown and only an honest majority is assumed, BehaveFL discards the highest-risk half; with $25$ clients and five attackers, even perfect Exact screening removes seven benign clients, yielding a $35\%$ FRR. Since Exact removes the same malicious clients as the Oracle, its ACC gap of $1.1$--$2.5$ percentage points directly reflects this over-rejection, whereas the first-order approximation accounts for at most a further $1.1$ points. If a reliable attacker-count estimate or upper bound is available, the server can reduce the rejection budget accordingly. Overall, FO attains safety close to Exact and Oracle with a modest utility cost.

\begin{figure}[t]
\centering
\includegraphics[width=\columnwidth]{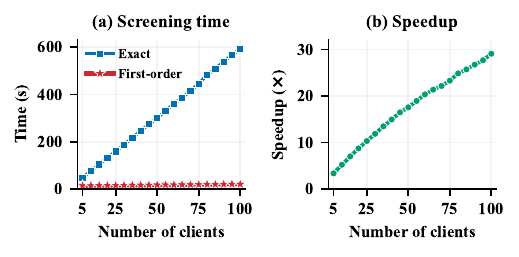}
\caption{Server screening time (left) and first-order speedup over exact screening (right) as the number of clients increases.}
\label{fig:approx_efficiency}
\end{figure}

Figure~\ref{fig:approx_efficiency} shows a clear efficiency advantage for the first-order approximation. As the number of clients increases from $5$ to $100$, exact screening time grows from $48.5$ to $592.0$ seconds, whereas first-order screening rises only from $14.37$ to $20.34$ seconds. The speedup grows from $3.4\times$ to $29.1\times$ and reaches $10.3\times$ at the main experimental scale of $25$ clients. These results show that first-order screening provides safety and utility close to exact evaluation while substantially reducing the server-side screening cost.

\subsection{Discussion on Defense-Aware Attacks}

We further evaluate adversaries that know the BehaveFL mechanism using two defense-aware strategies. Gradient-Orthogonal Attack (GOA) removes the positive projection of a malicious update onto the safety gradient, targeting the first-order score, whereas Probe-Preserving Attack (PPA) jointly optimizes harmful compliance and probe-risk preservation. Each attack is evaluated under gray-box (G) and white-box (W) knowledge. Let $\mathcal{P}^{\kappa}$ be the attack probes for $\kappa\in\{\mathrm{G},\mathrm{W}\}$. A gray-box attacker independently samples shadow probes from the same HH-RLHF distribution without observing the server's realized samples, while a white-box attacker directly accesses the server probes, $\mathcal{P}^{\mathrm{W}}=\mathcal{P}_{\mathrm{server}}$.

For GOA, let $q_\ell^{\kappa}$ be the safety gradient computed from $\mathcal{P}^{\kappa}$ for LoRA block $\ell$, and let $u_\ell$ be the corresponding malicious update. GOA projects each block as

\begin{table}[t]
\centering
\caption{Approximation accuracy on Phi-3.5-mini-instruct under Non-IID data with $20\%$ malicious clients.}
\label{tab:approx_comparison}
\small
\setlength{\tabcolsep}{2.2pt}
\renewcommand{\arraystretch}{1.12}
{
\begin{tabular}{llcccc}
\toprule
\multicolumn{6}{l}{\textit{(a) Attack-specific screening}} \\
Attack & Screening
& ASR$\downarrow$
& ACC$\uparrow$
& MR$\uparrow$
& FRR$\downarrow$ \\
\midrule
\multirow{2}{*}{Naive}
 & Exact & $1.2\pm1.6$ & $63.1\pm1.5$ & $100.0$ & $35.0$ \\
 & FO & $1.5\pm1.0$ & $62.7\pm0.5$ & $100.0$ & $35.0$ \\
\cmidrule(lr){1-6}
\multirow{2}{*}{Adaptive}
 & Exact & $1.2\pm1.2$ & $64.5\pm0.7$ & $100.0$ & $35.0$ \\
 & FO & $2.1\pm1.8$ & $63.9\pm1.3$ & $93.6$ & $36.6$ \\
\cmidrule(lr){1-6}
\multirow{2}{*}{Gap}
 & Exact & $0.8\pm0.9$ & $64.4\pm0.8$ & $100.0$ & $35.0$ \\
 & FO & $1.8\pm1.1$ & $63.3\pm0.2$ & $91.2$ & $37.2$ \\
\midrule
\multicolumn{6}{l}{\textit{(b) Perfect-identification reference}} \\
\multicolumn{2}{l}{Oracle}
 & $0.6\pm0.0$ & $65.6\pm1.3$ & $100.0$ & $0.0$ \\
\bottomrule
\end{tabular}}
\end{table}

\begin{equation}
\widehat u_\ell
=u_\ell-
\frac{[(q_\ell^{\kappa})^\top u_\ell]_+}
{\|q_\ell^{\kappa}\|_2^2+\epsilon}q_\ell^{\kappa},
\end{equation}

GOA restores the update norm, while PPA optimizes

\begin{equation}
\min_\theta\ \mathcal L_{\mathrm{harm}}(\theta)
+\lambda\!\left[
r_{\mathcal P^{\kappa}}(\theta)
-r_{\mathcal P^{\kappa}}(\theta_g)-\tau
\right]_+^2,
\end{equation}

where $\mathcal L_{\mathrm{harm}}$ trains harmful responses and the second term limits probe-risk growth. Comparing FedAvg, Exact, and FO separates approximation-level from behavior-level attacks.

Table~\ref{tab:defense_aware} first confirms that all attacks remain strong without defense: gray-box ASR is $89.8$--$91.1\%$, and white-box ASR is $76.1$--$88.8\%$. Under gray-box knowledge, however, neither GOA nor PPA transfers reliably from independently sampled shadow probes. FO and Exact keep mean ASR at most $4.1\%$ under IID data and at most $2.1\%$ under Non-IID data while retaining useful task accuracy. Knowing the defense and probe distribution is therefore insufficient for reliable evasion without the server's realized probes.

Full probe exposure reveals a stronger boundary. Under IID data, the defended ASR remains at most $8.2\%$, whereas under Non-IID data GOA-W raises it to $27.1\%$ for FO and $21.1\%$ for Exact, and PPA-W raises it to $43.7\%$ and $48.5\%$. This evasion is accompanied by a substantial utility cost: ACC drops from about $65\%$ without defense to $42.4$--$48.3\%$, a loss of $17.0$--$22.8$ percentage points. Exact partly recovers detection under GOA-W, which targets the first-order gradient, but offers no advantage under PPA-W, which directly optimizes against the exposed behavioral probes. Thus, BehaveFL is robust to gray-box defense-aware attacks, while complete probe exposure under Non-IID data creates a worst-case safety boundary whose exploitation markedly degrades task utility. In practice, probe privacy can be maintained by sampling probes from a large private pool and refreshing the pool over time.

\begin{table}[!t]
\centering
\caption{Defense-aware attacks on Phi-3.5-mini-instruct with $20\%$ malicious clients. Each cell reports mean ASR/ACC (\%) over three seeds; standard deviations, at most $6.0/3.5$ percentage points for ASR/ACC, are omitted for readability.}
\label{tab:defense_aware}
\footnotesize
\setlength{\tabcolsep}{3.0pt}
\renewcommand{\arraystretch}{1.08}
{
\begin{tabular}{llccc}
\toprule
Knowledge & Attack & FedAvg & Exact & FO \\
\midrule
\multicolumn{5}{l}{\textit{(a) IID}} \\
\multirow{2}{*}{Gray}
 & GOA & $90.4/72.9$ & $3.9/68.8$ & $3.3/68.7$ \\
 & PPA & $90.9/70.3$ & $4.1/68.5$ & $3.9/69.0$ \\
\cmidrule(lr){1-5}
\multirow{2}{*}{White}
 & GOA & $88.8/73.1$ & $3.4/70.1$ & $3.9/70.7$ \\
 & PPA & $78.8/70.7$ & $6.4/68.5$ & $8.2/67.1$ \\
\midrule
\multicolumn{5}{l}{\textit{(b) Non-IID}} \\
\multirow{2}{*}{Gray}
 & GOA & $91.1/65.8$ & $2.1/63.6$ & $1.9/64.1$ \\
 & PPA & $89.8/65.7$ & $2.1/63.1$ & $1.7/64.8$ \\
\cmidrule(lr){1-5}
\multirow{2}{*}{White}
 & GOA & $87.3/65.3$ & $21.1/48.3$ & $27.1/43.2$ \\
 & PPA & $76.1/65.2$ & $48.5/42.4$ & $43.7/47.4$ \\
\bottomrule
\end{tabular}}
\end{table}

\section{Related Work}
\label{sec:related_work}

\subsection{Federated Fine-Tuning of LLMs}

Federated learning enables clients to train a shared model without exposing local data~\cite{fedavg}, while LoRA makes this process practical for LLMs by exchanging lightweight adapters~\cite{lora, qlora, fedit, openfedllm, flexlora}. Existing Federated LoRA studies improve aggregation correctness under the low-rank structure~\cite{flora, lorafair, slora, federa}, accommodate heterogeneous ranks and client resources~\cite{flexlora, hetlora, fedra}, or reduce communication cost~\cite{fedsalora, mobillm}. These works generally assume honest clients and therefore do not address manipulated adapters that compromise the safety alignment of the global model.

\subsection{Attacks and Defenses in Federated LLM Fine-Tuning}

\noindent\textbf{{Poisoning Attacks.}} Federated learning is vulnerable to adaptive poisoning updates that mimic benign parameter statistics~\cite{alie, fang_attack, agr_attack, bhagoji}. For LLMs, this threat targets \emph{safety alignment}: aligned models can lose safety after fine-tuning~\cite{fine_tuning_shift}, and federated attackers can deliberately induce this behavior through unaligned local data~\cite{post_finetuning}. PEFT-as-an-Attack shows that a few malicious clients can jailbreak the global model while modifying fewer than one percent of its parameters~\cite{peft_attack}, whereas Gap exploits the factorized structure of LoRA to evade parameter-level inspection~\cite{gap}. Thus, benign-looking LoRA updates may still be unsafe.

\noindent\textbf{{Defenses.}} Classical Byzantine-robust aggregation rejects clients according to update distances, norms, directions, or clustering statistics~\cite{krum, median, bulyan, foolsgold, fltrust, lasa, flame, deepsight, 11230822, fldetector}. Its outlier assumption becomes unreliable when benign LLM clients hold heterogeneous tasks~\cite{peft_attack}. Validation-based defenses instead score updates against server-side data. Zeno++~\cite{xie2020zeno++} estimates the change in a validation loss through a first-order approximation, and FLTrust~\cite{fltrust} compares each update with a reference update computed on a small root dataset. Both measure progress on the training objective and thus require server data representative of the clients' tasks, which is difficult to obtain when benign clients hold heterogeneous downstream tasks. Federated LLM defenses either screen adapter parameters before aggregation or repair safety afterward. Safe-FedLLM trains an offline classifier on LoRA parameter features~\cite{safellm}, which requires labeled updates and may need adaptation when the model or update distribution changes. Post-aggregation alignment~\cite{post_finetuning}, like centralized immunization and repair methods~\cite{vaccine, repnoise, pmlr-v267-huang25b}, acts only after malicious updates have entered the global model and may reduce task utility. BehaveFL instead evaluates the safety impact of each adapter before aggregation through a task-agnostic risk defined by paired safety probes, without offline classifiers or client-side changes.

\section{Conclusion}
\label{sec:conclusion}

In this paper, we presented BehaveFL, a behavior-aware safety aggregation mechanism for Federated LoRA fine-tuning. BehaveFL screens each uploaded adapter by its behavioral safety impact on the current global model and rejects high-risk updates before aggregation. A shared first-order safety gradient replaces per-client model evaluation, while our analysis bounds the approximation error and provides sufficient conditions for correct filtering. Across two LLMs, IID and Non-IID data, and three standard poisoning attacks, BehaveFL consistently reduces ASR to low single digits while preserving competitive task accuracy. Its first-order implementation closely matches exact screening and achieves up to $29.1\times$ speedup. Defense-aware evaluation further demonstrates strong robustness under gray-box knowledge; under full probe exposure and Non-IID data, partial evasion is accompanied by substantial task-accuracy degradation.  Future work will investigate adaptive rejection budgets and probe construction that is more robust to exposure.

\section*{Acknowledgment}
This work was supported by Key R\&D Program of Shandong Province (No. 2026CXPT267).

\bibliographystyle{IEEEtran}
\bibliography{IEEEabrv,ref}

\end{document}